\documentclass[%
 reprint,
 superscriptaddress,
 amsmath,amssymb,
 aps, pra,
 floatfix,
]{revtex4-2}

\usepackage{graphicx}
\usepackage{dcolumn}
\usepackage{bm}
\usepackage{float}
 
\usepackage{siunitx}
\usepackage{hyperref}
\usepackage{cleveref}
\usepackage[normalem]{ulem}
\usepackage{comment}
\usepackage{xcolor}
\newif\ifshowrev
\showrevtrue

\begin{document}
\preprint{APS/123-QED}

\title{Thermoelectric limits to the detection of nonreciprocal charge transport in \texorpdfstring{YBa$_2$Cu$_3$O$_{7-\delta}$}{YBa2Cu3O7-δ} Tesla valves}

\author{Núria Alcalde-Herraiz}
\email{herraiz@chalmers.se}
\affiliation{Department of Microtechnology and Nanoscience, Chalmers University of Technology, 41296 Gothenburg, Sweden}

\author{Karn Rongrueangkul}
\affiliation{Department of Microtechnology and Nanoscience, Chalmers University of Technology, 41296 Gothenburg, Sweden}

\author{Viktor Frilén}
\affiliation{Department of Physics, Gothenburg University, 41296 Gothenburg, Sweden}

\author{Johannes Hofmann}
\affiliation{Department of Physics, University of Gothenburg, 41296 Gothenburg, Sweden}
\affiliation{Nordita, Stockholm University and KTH Royal Institute of Technology, 10691 Stockholm, Sweden }

\author{Ulf Gran}
\affiliation{Department of Physics and Astronomy, Chalmers University of Technology, 41296 Gothenburg, Sweden}

\author{Alexei Kalaboukhov}
\affiliation{Department of Microtechnology and Nanoscience, Chalmers University of Technology, 41296 Gothenburg, Sweden}

\author{Floriana Lombardi}
\affiliation{Department of Microtechnology and Nanoscience, Chalmers University of Technology, 41296 Gothenburg, Sweden}

\author{Thilo Bauch}
\email{thilo.bauch@chalmers.se}
\affiliation{Department of Microtechnology and Nanoscience, Chalmers University of Technology, 41296 Gothenburg, Sweden}

\date{\today}

\begin{abstract}
We present nonlinear transport measurements on nanoscale Tesla valves (TVs) patterned from \mbox{50~nm}- and \mbox{10~nm}-thick YBa$_2$Cu$_3$O$_{7-\delta}$ (YBCO) films, with widths from \mbox{220~nm} down to \mbox{75~nm}, in the normal state at $T\approx100$~K and at current densities up to $\approx 10$~MA\,cm$^{-2}$. We determine the resolution with which a nonreciprocal voltage can be measured in such nanostructures, and the mechanisms that limit it. After correcting for the drift of the bath temperature, this resolution is 0.04--0.3~mV, corresponding to a relative resolution of $10^{-4}$ of the applied voltage. In \mbox{10~nm}-thick TVs we observe a voltage asymmetry of up to 0.5~mV. Finite-element electrothermal simulations indicate that a voltage of this magnitude is generated by thermoelectric effects, due to nonuniform Joule heating in combination with spatial variations of the Seebeck coefficient, and the asymmetry is strongly reduced is strongly reduced when the current injection points are widened.
Although TVs are designed to exhibit a polarity-dependent resistance for hydrodynamic electron flow, our measurements are accounted for without invoking such a flow. We estimate that inertial effects would generate voltages of order $1~\mu$V or less in our devices. These results establish thermoelectricity as a major source of second-order signals in cuprate nanostructures and provide a framework for interpreting nonreciprocal transport experiments in quantum materials.
\end{abstract}

\maketitle
\section{INTRODUCTION}

Nonreciprocal charge transport, i.e. a resistance that depends on the direction of the current, is of great interest both for electronic applications and as a probe of the electronic properties of quantum materials~\cite{rikken2001electrical,tokura2018nonreciprocal}. In a two-terminal conductor the linear response is reciprocal. To lowest order, a polarity dependence of the voltage arises from a term
quadratic in the current, $V = R_1 I + R_2 I^2$. A nonzero $R_2$ requires broken inversion symmetry, which can originate from the crystal structure, from an electronic order, or from the geometry of the device. Prominent examples of nonreciprocal responses are the electrical magnetochiral anisotropy in a magnetic field~\cite{rikken2001electrical}, the nonlinear Hall effect induced by the Berry curvature dipole~\cite{sodemann2015quantum,ma2019observation}, the nonlinear transport induced by the quantum metric~\cite{gao2023quantum,wang2023quantum} and the superconducting diode effect~\cite{nadeem2023superconducting, qi2025high}. Second-order responses are considered promising for rectification and frequency mixing up to the terahertz range~\cite{isobe2020high}. At the same time they give access to symmetry properties and to the quantum geometry of the electronic states, which are not accessible in the linear response.

Inversion symmetry can also be broken by the shape of a nanostructure, as in ballistic rectifiers~\cite{song1998nonlinear}. A different example is the Tesla valve (TV)~\cite{Tesla1920}, a channel with side loops in which a fluid experiences a larger resistance when flowing in one direction than in the other. The resulting diodicity is an inertial effect that sets in at sufficiently large Reynolds numbers~\cite{nguyen2021early}. Using this geometry directional transport effects have been reported for electrons in graphene~\cite{geurs2020rectification} and GaAs~\cite{sarypov2026electron}, and for phonons in graphite~\cite{huang2024graphite}.

Hydrodynamic transport is of particular interest in the strange-metal phase of the high-temperature cuprate superconductors, which continues to defy a complete theoretical understanding~\cite{ keimer2015quantum,phillips2022stranger}. Its hallmark is a resistivity that is linear in temperature ($T$) over a wide
range. Above $300$~K, the resistivity exceeds the Mott--Ioffe--Regel limit without saturating~\cite{martin1990normal,ando2004electronic,bach2011high}. Upon cooling it remains linear down to the superconducting transition and, when superconductivity is suppressed, it extrapolates to a nearly vanishing intercept at $0$~K~\cite{fournier1998insulator, proust2002heat,cooper2009anomalous,legros2019universal}. This $T$-linear resistivity suggests that momentum relaxes on a nearly universal timescale, the so-called Planckian time $\tau_{\mathrm{Pl}} \sim \hbar/(k_B T)$, which is defined by fundamental constants, $\hbar$ the reduced Planck constant and $k_B$ the Boltzmann constant, and temperature alone~\cite{marel2003quantum, zaanen2004temperature,Sachdev2011,bruin2013similarity,hartnoll2015theory, shekhter2026universal}. While recent work has argued that these observations can be reconciled within Fermi liquid framework~\cite{ramshaw2026emergence}, another research direction attributes them to the breakdown of Landau's quasiparticle description~\cite{legros2019universal}. Motivated by the holographic duality~\cite{maldacena1999large,davison2014holographic, hartnoll2018holographic}, it has been proposed that the strange metal is a strongly interacting quantum fluid with minimal viscosity, in which turbulent flow could develop even on the nanometer scale~\cite{zaanen2019SciPost}. Recent advances in the thin film technology and nanofabrication of YBa$_2$Cu$_3$O$_{7-\delta}$ (YBCO) made it possible to realize nanostructures with pristine properties down to widths of a few tens of nanometers~\cite{Nawaz2013PC,Arpaia2018,trabaldo2022mapping}. This makes YBCO TVs a natural testbed for such proposals.

The detection of a nonreciprocal response due to hydrodynamic transport is experimentally challenging. The second-order voltage is typically a small fraction of the linear one, and large current densities are needed both to approach the inertial regime and to resolve it. The resulting Joule heating is generally nonuniform across the device, which can generate thermoelectric voltages in the presence of spatial variations of the Seebeck coefficient, for example due to doping inhomogeneity. Such voltages scale quadratically with current and are even under current reversal. As a result, they possess the same symmetry as a hydrodynamic second-order response and cannot be distinguished from it by current reversal or harmonic detection alone. Indeed, nonreciprocal signals observed in NbAs nanobelts~\cite{zhang2021thermoelectric} and in FeSe~\cite{nagata2025field} have been attributed to thermoelectric effects in combination with nonuniform Joule heating and geometrical asymmetry. Moreover, thermoelectric voltages are a known spurious contributions to harmonic measurements of spin-orbit torques~\cite{roschewsky2019spin}. Moreover, a drift of the sample temperature between measurements at opposite polarity translates into an apparent nonreciprocity through the temperature dependence of the resistance, and has to be corrected for. In nanostructures these contributions are expected to be enhanced by current crowding at constrictions and by the larger relative weight of local inhomogeneities. In this respect, it is of particular importance to establish the resolution with which a nonreciprocal voltage can be determined in a nanoscale device, and to identify the mechanisms which limit it.

Here we report nonlinear transport measurements on nanoscale TVs and reference bridges fabricated from slightly overdoped YBCO films with thicknesses of \mbox{50~nm} and \mbox{10~nm}, and widths ranging from \mbox{220~nm} to \mbox{75~nm}. All devices are characterized in the normal state at $T\approx100$~K, with current densities reaching $\approx10~\mathrm{MA\,cm^{-2}}$. We quantify the contributions of Joule heating, thermal drift and thermoelectric effects to the measured voltage asymmetry, and we compare the measurements with finite-element electrothermal and hydrodynamic simulations. We find that the voltage asymmetry observed in our devices is accounted for by thermoelectric effects, and that it is reduced by engineering the temperature profile through the device geometry. Any contribution from hydrodynamic electron flow remains below our resolution. These findings are instrumental in the design of nanoscale devices aimed at detecting second-order transport of hydrodynamic origin. At the same time they define the experimental conditions which have to be met to search for hydrodynamic electron flow in the strange metal phase of cuprates.

This paper is organized as follows. In Sec.~\ref{methods} we describe the devices, the measurement technique and the correction for the thermal drift. Section~\ref{results} is dedicated to the voltage asymmetry measured in TVs of various dimensions and to its comparison with electrothermal simulations. In Sec.~\ref{discussion} we discuss the resolution limits, the requirements for inertial electron flow on the basis of hydrodynamic simulations and the implications for other nonreciprocal transport experiments. Our conclusions are presented in Sec.~\ref{conclusions}.

\section{METHODS} \label{methods}
\begin{figure}
    \centering
    \includegraphics[width=1
    \linewidth]{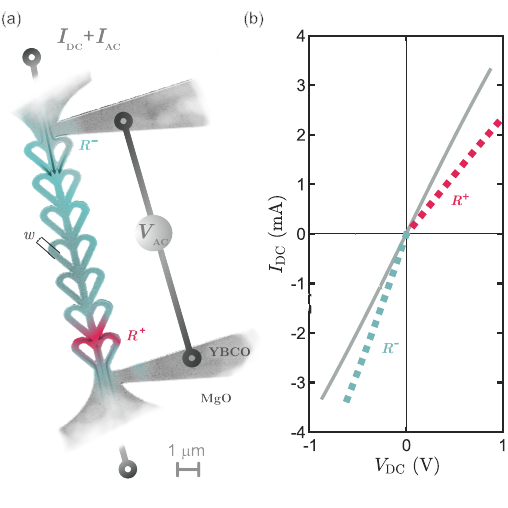}
    \caption{\textbf{Experimental approach to detect nonreciprocal transport in a TV}. (a) False-colored SEM image of the Tesla valve device: seven valves in series, channel width $w = 220$~nm. AC and DC current bias injection points are indicated together with the voltage drop $V_{\mathrm{AC}}$. Cyan arrows and colored region denote the bias direction where low resistance, $R^-$, is expected given electron fluid-like transport. In contrast pink arrows and colored region indicate the reversed high-resistance direction, $R^+$. (b) $I\text{--}V$ curve for a bridge (grey line) superposed to the schematic response expected for a Tesla valve device (cyan/pink markers corresponding to $R^-$/$R^+$ from panel (a)).}
    \label{Fig:methods}
\end{figure}

\begin{figure*}
\includegraphics[scale=1]{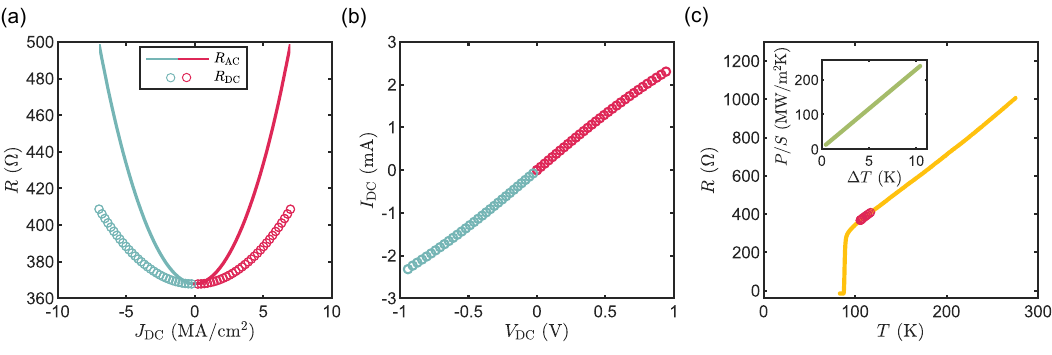}
\caption{\label{Fig:methods_measurements} \textbf{Current-driven resistance and temperature response of a Tesla valve.}
(a) Resistance as a function of DC current density. The solid line shows the measured differential resistance, $R_{\mathrm{AC}}$, while the dotted line represents the reconstructed DC resistance, $R_{\mathrm{DC}}$.
(b) Reconstructed $I$--$V$ curve obtained from $R_{\mathrm{DC}}$ in panel (a).
(c) Resistance as a function of temperature for the Tesla valve. Pink markers indicate the resistance increase under applied bias current from panels (a) and (b). \textit{Inset:} Dissipated power per unit area as a function of the device temperature increase.}
\end{figure*} 

To search for nonreciprocal transport in the normal state of YBCO, we followed the experimental approach illustrated in Fig.~\ref{Fig:methods}. We compare two types of devices: Tesla valves and reference bridges. Each Tesla valve device consists of seven symmetric Tesla valves (STVs) \cite{liu2022scaling} connected in series with channel width $w = 220$~nm, see the false-colored scanning electron microscope (SEM) image in
Fig.~\ref{Fig:methods}(a). Here, symmetric means that the two bypass branches of each valve split from the main channel at the same position and are mirror-symmetric with respect to the channel axis, in contrast to the staggered branches of Tesla's original design ~\cite{Tesla1920}. Tesla valves are  structures engineered to exhibit polarity-dependent resistance in the hydrodynamic transport regime, providing a possible signature of hydrodynamic electron flow. In contrast, bridges correspond to the central segment of the TVs and preserve structural symmetry. Consequently, they are expected to exhibit polarity-independent transport and serve as control samples. The comparison between the two structures should allow us to discern nonreciprocal effects induced by the TV geometry. Both types of devices were fabricated from YBCO thin films with thicknesses of \mbox{10~nm} and \mbox{50~nm}, grown on MgO(110) substrates by pulsed laser deposition. The films were patterned using electron-beam lithography, followed by Ar ion-beam etching, as established in references~\cite{Nawaz2013PC,Arpaia2019}. 

The measurement conditions were chosen to maximize a possible nonreciprocal response of hydrodynamic origin within the experimentally accessible parameter range: an electronic system behaves as a fluid when momentum-conserving electron-electron collisions dominate over momentum-relaxing scattering processes, such as impurity, phonon, or Umklapp scattering. This requires the device width $w$ to satisfy $l_{\mathrm{MC}}\lesssim w\lesssim l_{\mathrm{MR}}$, where $l_{\mathrm{MC}}$ and $l_{\mathrm{MR}}$ are the momentum-conserving and the momentum-relaxing mean free path, respectively~\cite{gurzhi1968hydrodynamic, fritz2024hydrodynamic,hui2025hydrodynamics}. A simple estimate $l_{\mathrm{MR}} \sim v_F\,\tau_{\mathrm{Pl}}$, where $v_F$ is the Fermi velocity, gives $l_{\mathrm{MR}} \approx 30$~nm at $T=100$~K~\cite{borisenko2006kinks}.  This value is smaller than the width of our devices, and the condition $w <l_{\mathrm{MR}}$ can at best be approached with our narrowest TVs. The diodicity of a TV relies on inertial effects, for which the fluid viscosity, $\eta \propto l_{MC}$ in the kinetic picture,  becomes a key parameter. In the strange metal phase, the observed linear-in-temperature resistivity suggests a Planckian dissipation timescale, which has been argued to place the electronic fluid near the minimal-viscosity limit. Such a low-viscosity electron fluid can support large Reynolds numbers, for which inertial effects dominate over viscous dissipation. We therefore aim to maximize the Reynolds number Re of the minimal-viscosity fluid, which is given by~\cite{zaanen2019SciPost}
\begin{equation}
    Re = \frac{\sqrt{2}\, v_{\mathrm{tr}} w \mu}{A_\eta\, v_\mu\, l_\mu\, k_B T},
    \label{Reynolds}
\end{equation}
where $v_{\mathrm{tr}}$ is the characteristic transport velocity, $w$ the device width, $\mu$ the chemical potential, $A_\eta = 1/4\pi$, $v_\mu = \sqrt{2\mu/m_e}$ an intrinsic velocity scale similar to the Fermi velocity and $l_\mu = \hbar/(\sqrt{m_e\mu})$ the chemical-potential length defined in terms of the electron mass $m_e$~\cite{zaanen2019SciPost}. For $\mu\approx1$~eV~\cite{zaanen2019SciPost} one obtains $v_\mu\approx6\times10^{5}$~m\,s$^{-1}$ and $l_\mu\approx0.3$~nm. Therefore, experimentally, large values of $Re$ can be achieved by increasing $v_{\mathrm{tr}}$ through high current densities up to the electromigration limit \cite{trabaldo2022mapping}; operating near $T \approx 100\,\mathrm{K}$, where slightly overdoped YBCO remains in the strange metal phase; and tuning the device width $w$. Whether these conditions are sufficient for inertial effects to develop is discussed in Sec.~\ref{disc_hydro}.

A nonreciprocal response of the TV should appear as a direction-dependent resistance or, equivalently, as an asymmetry in the current--voltage characteristics ($I\text{--}V$), quantified by $\Delta V = |V_{\mathrm{DC}}(I_{\mathrm{DC}})|-|V_{\mathrm{DC}}(-I_{\mathrm{DC}})|$. As illustrated in Fig.~\ref{Fig:methods}(b), the asymmetric response of the Tesla valve (cyan and pink curves) corresponding to two current bias polarities shown in Fig.~\ref{Fig:methods}(a), contrasts with the symmetric response of the reference bridge (grey curve).

To systematically probe this asymmetry, we measure the AC resistance $R_{\mathrm{AC}}$ using lock-in amplifiers by applying a DC and AC current bias and probing the resulting AC voltage, see Fig.~\ref{Fig:methods}(a) and Supplemental Material~I. This approach allows for a controlled increase of the DC current density, and thus the transport velocity $v_{\mathrm{tr}}$, while maximizing the signal-to-noise ratio, i.e. enhancing sensitivity to asymmetries in the $I\text{--}V$ characteristics.
The resulting $R_{\mathrm{AC}}$ as a function of DC current density $J_{\mathrm{DC}}$, for positive and negative current polarities is shown in Fig.~\ref{Fig:methods_measurements}(a). From this signal, the DC resistance $R_{\mathrm{DC}}$ of Fig.~\ref{Fig:methods_measurements}(a) can be obtained by reconstructing the current--voltage characteristics displayed in Fig.~\ref{Fig:methods_measurements}(b), see Supplemental Material~I for details. A nonreciprocal response of hydrodynamic origin would result in an $I\text{--}V$ similar to Fig.~\ref{Fig:methods}(b). However, physical and instrumental mechanisms such as Joule heating, instrument electronics drift and thermoelectric effects can also contribute to the response. Therefore, disentangling these contributions is key for determining how accurately a nonreciprocal voltage can be resolved. 
Among these effects, Joule heating can already be identified from the parabolic dependence observed in Fig.~\ref{Fig:methods_measurements}(a). This interpretation is supported by using the previously measured resistance versus temperature, Fig.~\ref{Fig:methods_measurements}(c), to convert the DC resistance increase from Fig.~\ref{Fig:methods_measurements}(a) into a temperature rise $\Delta T$. Plotting the dissipated DC power per unit area as a function of the extrapolated $\Delta T$  shown in the inset of Fig.~\ref{Fig:methods_measurements}(c) yields a linear dependence, as expected for Joule heating with a temperature independent thermal boundary resistance between YBCO and substrate. The extracted thermal boundary conductance of the YBCO/MgO interface, approximately $ \sigma_H = 20~\mathrm{MW\,m^{-2}K^{-1}}$, is consistent with values reported for 50-nm-thick YBCO films~\cite{kelkar1997thermal, prasher1997review}.

\begin{figure}
    \centering
    \includegraphics[width=1\linewidth]{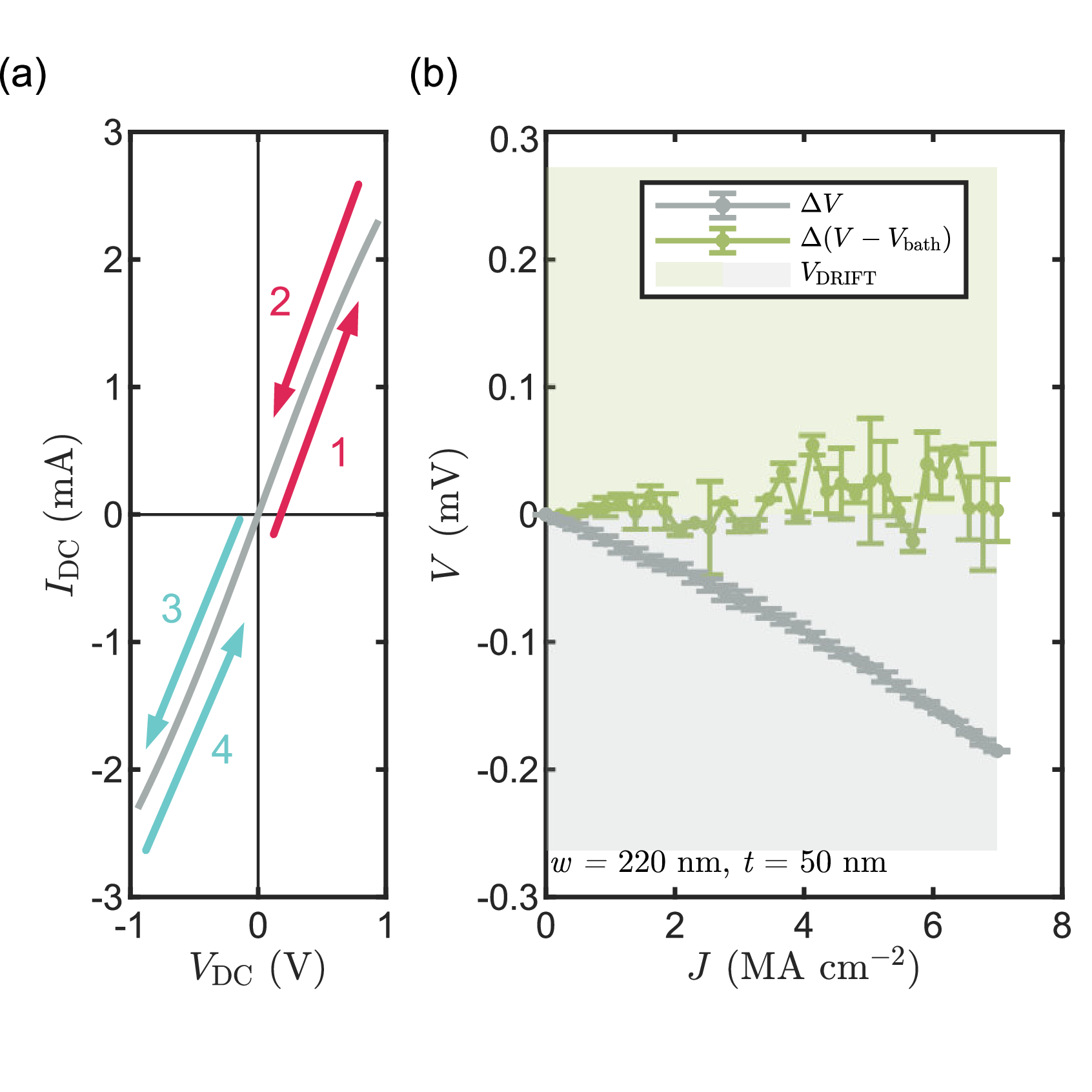}
    \caption{\textbf{Effect of the correction for the bath temperature drift on the voltage asymmetry of a 220-nm-wide TV.} (a) $I$--$V$ characteristics of the device, with colored arrows indicating the current sweep direction. (b) Voltage asymmetry as a function of current density before (grey) and after (green) subtraction of the estimated thermal bath voltage. 
    Markers show the mean value of the measured asymmetry $\Delta V$, $[(V^{(1)}(I_{DC}) - |V^{(3)}(-I_{DC})|) + (V^{(2)}(I_{DC}) - |V^{(4)}(-I_{DC})|)]/2$, and vertical bars denote $[(V^{(1)}(I_{DC}) - |V^{(3)}(-I_{DC})|) - (V^{(2)}(I_{DC}) - |V^{(4)}(-I_{DC})|)]/2$. The shaded regions are bounded by the maximum and minimum values of the electronics drift, $V_{\mathrm{DRIFT}}$.}
    \label{Fig:Thermalvoltagecontribution}
\end{figure}

To distinguish a nonreciprocal response of the device from Joule heating and instrumental contributions, we quantify the voltage asymmetry upon current polarity reversal. Figure~\ref{Fig:Thermalvoltagecontribution}(a) shows the $I$--$V$ characteristics of a 220-nm-wide TV, with arrows indicating the sweep direction. The polarity-dependent response is quantified by the voltage difference $\Delta V$, defined as the difference between the voltage signals measured during current sweeps from $0$ to $+I^{\max}_{DC}$ (sweep 1) and from $0$ to $-I^{\max}_{DC}$ (sweep 3), corresponding to $V^{(1)}(I_{DC}) - |V^{(3)}(-I_{DC})|$. Equivalently, $\Delta V$ can be determined from the return sweeps, from $+I^{\max}_{\mathrm{DC}}$ to $0$ (sweep 2) and from $-I^{\max}_{\mathrm{DC}}$ to $0$ (sweep 4), then $\Delta V = V^{(2)}(I_{DC}) - |V^{(4)} (-I_{DC})|$. 

To quantify the measurement resolution and monitor the instrumental drift, we additionally define a reference offset, $\Delta V_{\mathrm{DRIFT}}$, as the voltage difference between consecutive measurements acquired under the same current polarity. Specifically, $\Delta V_{\mathrm{DRIFT}}$ is given by $V^{(1)}(I_{DC}) - V^{(2)}(I_{DC})$ for positive currents and by $|V^{(3)}(-I_{DC})| - |V^{(4)}(-I_{DC})|$ for negative currents. Ideally, since these voltage pairs are measured under nominally identical conditions,  $\Delta V_{\mathrm{DRIFT}}$ should be zero in the absence of any thermal or measurement artifact. Rather than showing individual values of $\Delta V_{\mathrm{DRIFT}}$, we display its full range, from its minimum to its maximum over all measurements, as a shaded band, so that the voltage asymmetry can be compared directly with the instrumental drift.

To minimize contributions from device thermalization to $\Delta V_{\mathrm{DRIFT}}$, each measurement point was acquired every~21\,s, resulting in a total measurement duration of approximately~45\,min. However, still during this interval of time, the bath temperature can drift by up to ~50\,mK, see Supplemental Material~II. The temperature fluctuations are measured by a diode mounted on the chip holder and can be translated into a thermal bath voltage $V_{bath}$  by using the measured $R(T)$ from Fig.~\ref{Fig:methods_measurements}(c), see Supplemental Material~II. 

Then, $V_{bath}$ is subtracted from both the polarity-dependent signal, $\Delta V$, and the drift, $\Delta V_{\mathrm{DRIFT}}$, yielding corrected quantities that can be directly compared when assessing transport asymmetries. The overall data processing work-flow is summarized in Supplemental Material~III. 
A comparison of the voltage asymmetry before and after thermal correction is presented in Fig.~\ref{Fig:Thermalvoltagecontribution}(b) for a Tesla valve with a width of~\mbox{220~nm} patterned on a \mbox{50~nm} thick film. Before correction, $\Delta V$ growths linearly in magnitude with the current density, which could be mistaken for a directional asymmetry. 

After subtraction of $V_{bath}$, this deviation is eliminated: the polarity-dependent signal becomes independent of current density and oscillates around zero. This analysis demonstrates that the previously observed enhancement originates predominantly from the slow drift of the bath temperature during the measurement, rather than from a nonreciprocal response of the device. All voltage asymmetries presented in Sec.~\ref{results} are corrected in the same way. The larger scatter observed in the corrected data is attributed to fluctuations in the diode-based temperature measurement used to determine $V_{\mathrm{bath}}$.

\section{RESULTS} \label{results}

\begin{figure}
    \centering
    \includegraphics[width=1\linewidth]{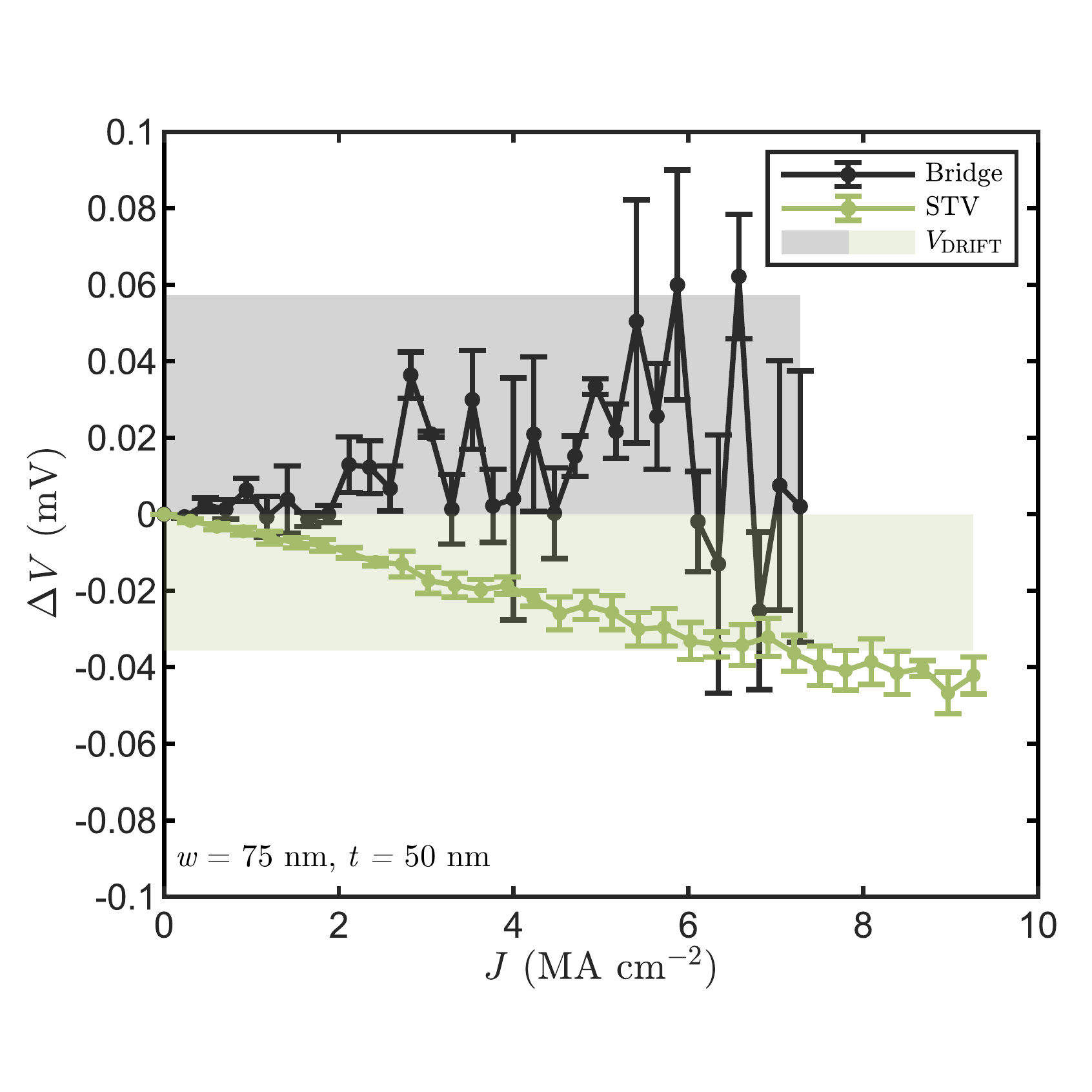}
    \caption{\textbf{Effect of device dimensions on voltage asymmetry.} Voltage asymmetry as a function of current density for a 50~nm-thick bridge and STV of width 75~nm. Markers show the mean value of $\Delta V$,  $[(V^{(1)}(I_{DC}) - |V^{(3)}(-I_{DC})|) + (V^{(2)}(I_{DC}) - |V^{(4)}(-I_{DC})|)]/2$, and vertical bars denote $[(V^{(1)}(I_{DC}) - |V^{(3)}(-I_{DC})|) - (V^{(2)}(I_{DC}) - |V^{(4)}(-I_{DC})|)]/2$. The shaded regions represent the range of the electronics drift $V_{\mathrm{DRIFT}}$ of the two devices.}
    \label{Fig:VthSize}
\end{figure}

Having established the resolution of the measurement on the 220-nm-wide Tesla valve, we next test narrower devices, with a width closer to $l_{\mathrm{MR}}$. Fig.~\ref{Fig:VthSize} presents the voltage asymmetry as a function of current density for a \mbox{75~nm}-wide STV and a control bridge fabricated from a \mbox{50~nm}-thick YBCO film. The bridge exhibits no measurable deviation from the electronic drift over the entire current-density range, indicating the absence of directional transport asymmetry. In contrast, the STV shows a slight increase in voltage asymmetry at the highest current densities, exceeding the drift within the experimental uncertainty. 
Although the observed effect is small, its confinement to the TV geometry motivates further study. 

\begin{figure*}
\includegraphics[scale=0.3]{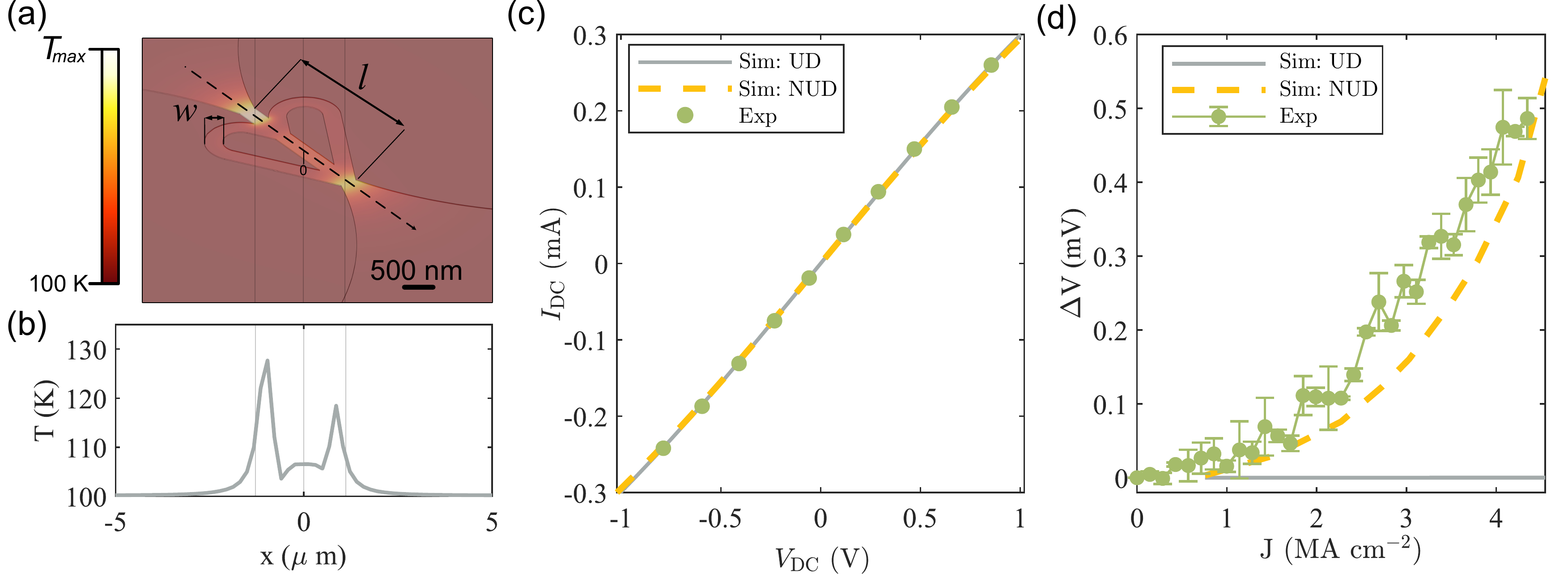}
\caption{\label{Fig:comsol}
\textbf{Comparison of simulated and measured transport nonlinearity in a 220-nm-wide Tesla valve patterned on a \mbox{10~nm}-thick YBCO film.}
(a) Geometric model of the TV used in the COMSOL simulations, showing the calculated temperature distribution under current bias. Device dimensions are indicated, and the dashed line marks the path along which the temperature profile is extracted.
(b) Temperature profile along the dashed line shown in panel (a) for uniformly doped  STV at $I_{\mathrm{bias}}=0.3$~mA.
(c) Current--voltage characteristics calculated for the uniformly doped (UD) and nonuniformly doped (NUD) Tesla valves, compared with the experimental measurements.
(d) Voltage asymmetry, $\Delta V$, as a function of applied current density, extracted from the data shown in panel (c).}
\end{figure*} 

In a next step, we aim to reduce the Joule heating contribution from our \mbox{50~nm}-thick device. Therefore, we fabricate TVs from thinner, \mbox{10~nm}-thick, YBCO films. The new film thickness is expected to improve thermal coupling to the MgO substrate, thus increasing the effective thermal conductance and mitigating overheating \cite{shi1993picosecond, sergeev1998electronic}. 
Because YBCO films with thicknesses below \mbox{15~nm} have higher resistivity \cite{poppe1992low,gao1995formation,tang2000thickness}, the TVs design was simplified to a single valve. This modification enables to reach current densities comparable to those achieved in the \mbox{50~nm}-thick devices, while remaining below the electromigration limit and within the voltage-compliance constraints of the measurement setup. 

Another possible route to increase the Reynolds number of Eq.~(\ref{Reynolds}) would be to use underdoped 10~nm YBCO films, where the strange metal regime extends closer to the superconducting transition \cite{Wahlberg2021}  and can therefore be accessed at lower temperatures. However, the higher sheet resistance of underdoped films~\cite{Arpaia2018}
limits the attainable current densities, and preserving their superconducting properties after patterning generally requires larger device dimensions.  For these reasons, we focus on overdoped 10~nm films and use the reduced thickness to improve thermalization. The resulting devices retain their superconducting properties, as indicated by the normalized critical current density as a function of temperature, $J_c/J_0(T)$ shown in Supplemental Material~IV.

However, as anticipated in the previous section, thermoelectric effects can also contribute to the measured $I\text{--}V$ response of our devices. Specifically, local variations in the Seebeck coefficient, $S$, originating from spatial inhomogeneities (nonuniform doping), can generate a thermoelectric voltage in the presence of a temperature gradient according to $\Delta V \propto \Delta S\,\Delta T$. Therefore, as a complementary approach, we simulate the coupled electrical and thermal response of the device using COMSOL Multiphysics software \cite{COMSOL6.4}. By solving the conventional charge-transport and heat-transfer equations, the model quantifies the Joule-heating-induced temperature distribution, hence describing temperature gradient regions, and the associated thermoelectric voltage expected in the absence of hydrodynamic effects, see Supplemental Material~V for details.
By comparing the simulated and measured responses, we evaluate whether the observed asymmetry is consistent with a purely thermal origin or if it points to an additional transport mechanism.

The results of this analysis are summarized in Fig.~\ref{Fig:comsol}. We first model a uniformly doped (UD) Tesla valve, i.e.~a device without spatial inhomogeneities, as shown in Fig.~\ref{Fig:comsol}(a). The simulations predict that, at the highest bias current, Joule heating raises the local temperature in the device by up to $\approx 30$~K above the bath temperature of 100~K, see Figs.~\ref{Fig:comsol}(a,b). Despite the heating, the calculated current--voltage characteristic closely reproduces the experimental data over the entire current range, Fig.~\ref{Fig:comsol}(c), validating the thermal model. The simulated response, however, exhibits a negligible voltage asymmetry, whereas the experimental data shows a finite asymmetric signal as compared in Fig.~\ref{Fig:comsol}(d). Joule heating
in a UD Tesla valve therefore does not produce a measurable directional asymmetry and cannot account for the asymmetric response observed experimentally. Since real devices may exhibit local variations in doping, we
next investigate whether such spatial inhomogeneities can generate a finite thermoelectric response.

Therefore, we introduce a localized doping variation at one of the current injection points of the STV, where the oxygen content is reduced from 6.81 to 6.70 and 6.75 in two adjacent regions, and simulate a nonuniformly doped (NUD) device. The corresponding Seebeck coefficients are taken from ref. \cite{cochrane1994seebeck}. Further details are given in Supplemental Material~V. The calculated current--voltage characteristic remains in close agreement with the experimental data, see Fig.~\ref{Fig:comsol}(c). In contrast to the UD case, however, the NUD simulation yields a finite nonlinear voltage asymmetry. The magnitude of the calculated asymmetry is comparable to that observed experimentally and exhibits a similar dependence on current density. These results show that, in the presence of a temperature gradient, spatial doping variations can induce thermoelectric effects that generate an asymmetric voltage response of the same order as the measured signal. 

\begin{figure}
    \centering
    \includegraphics[width=1\linewidth]{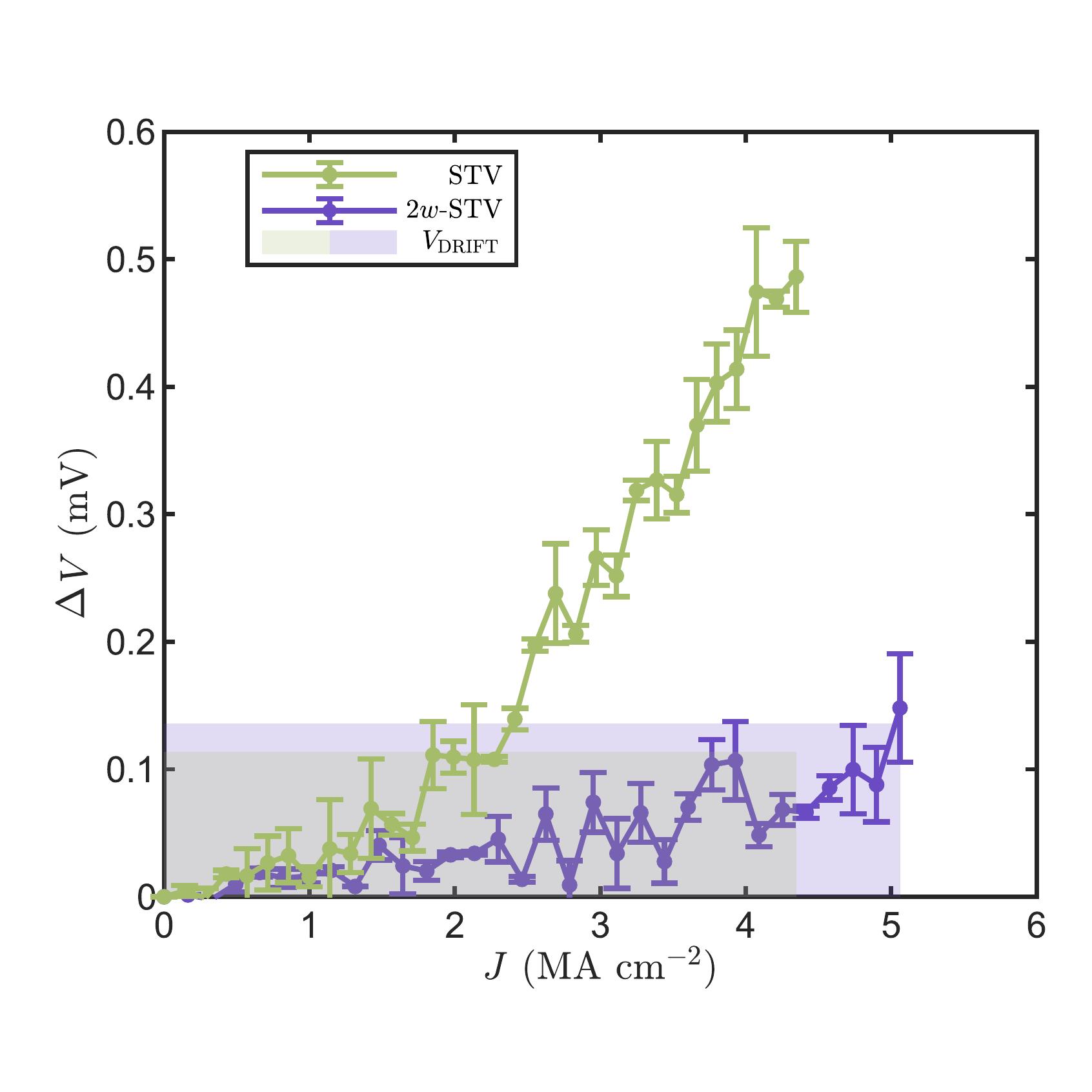}
    \caption{\textbf{Asymmetric voltage response in the STV and $2w$-STV patterned on a 10-nm-thick YBCO film.} Current-density dependence of the asymmetric voltage for the STV (green) and the $2\omega$-STV (purple). Symbols show the average of the two measurement configurations described in the text; error bars indicate the corresponding uncertainty. The shaded region denotes the electronics drift, $V_{\mathrm{DRIFT}}$.}
    \label{Fig:Comparison}
\end{figure}

Since the presence of spatial inhomogeneities in our devices cannot be controlled, we seek to reduce the thermoelectric voltage by engineering the temperature profile through device geometry.
Specifically, the width of the current injection points is increased from $w$ to $2w$, reducing current crowding and Joule heating in the region most vulnerable to thermoelectric effects. Simulations show that this modification reduces the local temperature variation by up to an order of magnitude, thereby suppressing thermoelectric contributions to the measured $I\text{--}V$ response, see Supplemental Material~V.

The transport measurements presented in Fig.~\ref{Fig:Comparison} are consistent with this interpretation. The symmetric Tesla valve (STV) in  Fig.~\ref{Fig:Comparison} exhibits deviations that exceed the electronic drift, whereas the widened $2w$-STV geometry shows deviations comparable to $\Delta V_{DRIFT}$. The reduction of the asymmetry by  a factor of about 7 at $J\simeq 4~$MA cm$^2$ indicates a reduced sensitivity to doping inhomogeneities. Although the geometric modification may also affect the
hydrodynamic response, this behavior suggests that the measured asymmetry is primarily governed by thermoelectric effects, with any possible hydrodynamic contribution remaining below the present level of detection.

\section{DISCUSSION} \label{discussion}

\subsection{Resolution limits for nonreciprocal transport} \label{disc_limits}
Taken together, our results indicate that the voltage asymmetry $\Delta V = |V_{\mathrm{DC}}(I_{\mathrm{DC}})|-|V_{\mathrm{DC}}(-I_{\mathrm{DC}})|$ measured in YBCO TVs is of thermoelectric origin, and that the resolution of the measurement is set by the drift between consecutive sweeps. The corresponding contributions are compared in Table~\ref{tab:budget}.

\begin{table}[b]
\caption{\label{tab:budget} Contributions to the voltage asymmetry $\Delta V$ of YBCO TVs, relative to the applied voltage $V$, at $T\approx100$~K and current densities of 5--10~MA\,cm$^{-2}$. The value for inertial flow is an upper estimate, see Sec.~\ref{disc_hydro} and Supplemental Material~VI.}
\begin{ruledtabular}
\begin{tabular}{lcc}
Contribution & Scaling & $\Delta V/V$ \\
\hline
Bath temperature drift & $\delta T_{\mathrm{bath}}/T$ & $(1$--$4)\times10^{-4}$ \\
Electronics drift & & $(1$--$3)\times10^{-4}$ \\
Thermoelectric, STV (10~nm) & $2\Delta S\,\Delta T/V$ & $\approx 5\times10^{-4}$ \\
Thermoelectric, $2w$-STV (10~nm) & & $\approx 10^{-4}$ \\
Inertial flow (upper estimate) & $m^* v_{\mathrm{tr}}^2/(eV)$ & $10^{-8}$--$10^{-6}$\\
\end{tabular}
\end{ruledtabular}
\end{table}

A change $\delta T_{\mathrm{bath}}$ of the bath temperature between the measurements at opposite current polarity generates the apparent asymmetry $\Delta V_{\mathrm{bath}}/V \approx \delta T_{\mathrm{bath}}/T$ for a $T$-linear resistance, i.e. $(1$--$4)\times10^{-4}$ for 15--45~mK (see Supplemental Material~II). This contribution is linear in the current, and we correct for it by monitoring the bath temperature. The remaining drift band, of the order of $10^{-4}$ of the applied voltage, is the resolution of the present measurement. An improvement by one order of magnitude requires the sample temperature to be stable within 1~mK.

The thermoelectric voltage, instead, is driven by the Joule heating of the device itself. A region whose Seebeck coefficient differs by $\Delta S$ from that of its surroundings, and whose two ends differ in temperature by $\Delta T$, generates the voltage
\begin{equation}
V_{\mathrm{th}} \approx \Delta S\,\Delta T, \qquad \Delta T \sim \frac{\rho J^2 t}{\sigma_H},
\label{eq:thermo}
\end{equation}
where $\rho$ and $t$ are the resistivity and the thickness of the film, $J$ is the local current density and $\sigma_H$ the thermal boundary conductance. $V_{\mathrm{th}}$ is quadratic in the current and enters the asymmetry as $\Delta V = 2V_{\mathrm{th}}$. In YBCO the Seebeck coefficient depends strongly on the doping level~\cite{obertelli1992systematics}, and local variations of the oxygen content act as thermocouples distributed along the device. The asymmetry of up to 0.5~mV measured in the \mbox{10~nm}-thick STV corresponds to an effective Seebeck variation $\Delta S\approx 10~\mu$V\,K$^{-1}$ for the simulated $\Delta T\approx 20$--$30$~K, see Fig.~\ref{Fig:comsol}(b), which is of the order of the variation assumed in the simulations (see Supplemental Material~V). It is more pronounced than in the \mbox{50~nm}-thick devices, most probably due to the fact that ultrathin films are more susceptible to local variations of the oxygen content.

A thermoelectric voltage can be distinguished from a hydrodynamic nonreciprocal response in two ways. The first is to modify the temperature profile through the device geometry. In the $2w$-STV, the simulated temperature increase at the current injection points is strongly reduced (see Supplemental Material~V), and $\Delta V$ decreases to a value comparable to the drift level. This is consistent with a thermoelectric origin. The second approach would be to measure the frequency dependence of the second-harmonic voltage. Here, a thermoelectric voltage follows the temperature of the film, which relaxes within $\tau_{\mathrm{th}}\approx C\,t/\sigma_H \sim 1$~ns, where $C$ is the volumetric heat capacity~\cite{peralta1991simultaneous}. Its second-harmonic component is suppressed for ac currents of frequency well above $1/(4\pi\tau_{\mathrm{th}})$, whereas a hydrodynamic response may persist at these frequencies.

\subsection{Requirements for inertial electron flow} \label{disc_hydro}

We now discuss which conditions need to be met to observe a nonreciprocal response of hydrodynamic origin in a cuprate TV. In classical fluids, an appreciable diodicity has been observed at a Reynolds number $\mathrm{Re}\approx200$, associated with the onset of unsteady flow in the reverse direction~\cite{nguyen2021early}. For the electron fluid in graphene, preturbulent flow has been predicted for Reynolds numbers between 10 and 50~\cite{gabbana2018prospects}. For the minimal-viscosity model of Eq.~(\ref{Reynolds}), we estimate $\mathrm{Re}\sim 40-320$ for our 75-nm-wide TV at the largest current densities (see Supplemental Material VI A). Thus, the Reynolds number alone suggests that inertial effects could become appreciable.

However, $\mathrm{Re}$ compares the inertia of the fluid only with its viscous dissipation, while electrons in a solid also lose momentum to the lattice. This adds a friction term $-\mathbf{v}/\tau_{\mathrm{MR}}$ to the Navier--Stokes equation~\cite{hui2025hydrodynamics,goy2023preturbulence}. For appreciable hydrodynamic rectification, nonlinear advection has to compete with both viscosity and momentum relaxation. In addition to $\mathrm{Re} \gtrsim 1$, this requires
\begin{equation}
    \frac{\Gamma}{\mathrm{Re}} = \frac{w}{v_{\rm tr}\tau_{\mathrm{MR}}} = \frac{w}{l_d} \lesssim 1, \label{eq: Re/Gamma cond}
\end{equation}
where $l_d$ is the drift length, $w$ the device width, and $\Gamma$ the dimensionless momentum-relaxation rate (see Supplemental Material VI A). This criterion is in agreement with numerical simulations of the momentum-relaxing Navier--Stokes equations, in which the preturbulent flow behind an obstacle is suppressed unless $l_d$ is comparable to or larger than the size of the obstacle~\cite{goy2023preturbulence}. 

To investigate these conditions in the experimental Tesla-valve geometry, we perform finite-element simulations for the stationary incompressible Navier--Stokes equations including momentum relaxation (see Supplemental Material VI B). In the absence of momentum relaxation, the simulations yield a diodicity of $1.07$ at $\mathrm{Re}=300$. This corresponds to a relative voltage asymmetry $\Delta V/V = 7\%$, which is substantially larger than the experimental resolution of order $10^{-4}$ (see Table~\ref{tab:budget}). Increasing momentum relaxation strongly suppresses the hydrodynamic rectification, with the diodicity approaching unity when $\Gamma/\mathrm{Re}$ increases. Already at $\Gamma/\mathrm{Re} = 1$, the simulation yields a relative voltage asymmetry of $|\Delta V|/V = 5\times 10^{-4}$ for $Re=300$, which corresponds to a suppression of more than $99\%$ compared with the absence of momentum relaxation ($\Gamma=0$) but would still be above the measurement resolution. For the experimental parameters, however, we estimate $\Gamma/\mathrm{Re} = 3000-20000$, which places the experiment deep in the momentum-relaxation-dominated regime, where appreciable hydrodynamic rectification is not expected (see Supplemental Material VI A).

The condition $l_d \gtrsim w$ (corresponding to $\mathrm{Re} \gtrsim \Gamma$) becomes less restrictive at low temperatures, provided that superconductivity is suppressed and that the $T$-linear resistivity persists. For $\tau_{\mathrm{MR}} = \tau_{\mathrm{Pl}}  = \hbar/(k_B T)$, the criterion reads $w\,T \lesssim \hbar v_{\mathrm{tr}}/k_B$. For the estimated transport velocities $v_{\rm tr}\approx 50-350\,\mathrm{m\, s^{-1}}$ at $J = 10$~MA\,cm$^{-2}$, this corresponds to $w\,T \lesssim 0.4$--$2.6$~nm\,K. A TV with $w = 75$~nm would thus need to operate below 5--40~mK. Such current densities cannot be sustained at low temperatures, since the thermal boundary conductance decreases upon cooling~\cite{kelkar1997thermal, prasher1997review}.

The restrictive condition on momentum relaxation comes from the large difference between the microscopic Fermi velocity $v_F$ and the macroscopic drift velocity $v_{\rm tr}$. Even at the largest current densities that the film can sustain, $v_{\rm tr}$ remains about three orders of magnitude smaller than $v_F$ in our device~\cite{trabaldo2022mapping}. With $l_{\mathrm{MR}} = v_F\tau_{\mathrm{MR}}$, Eq.~(\ref{eq: Re/Gamma cond}) can be rewritten as $l_{\mathrm{MR}}/w \gtrsim v_F/v_{\mathrm{tr}}$. Consequently, appreciable inertial effects require a momentum-relaxing mean free path that exceeds the device width by about three orders of magnitude. This is far more restrictive than the condition $w \lesssim l_{\mathrm{MR}}$ for conventional hydrodynamic transport (see Sec.~\ref{methods}). In the GaAs TV of Ref.~\cite{sarypov2026electron}, instead, drift velocities of $\approx 2\times10^{5}$~m\,s$^{-1}$ are reached, which greatly reduces the separation between microscopic and transport velocity scales, while $l_{\mathrm{MR}}$ also exceeds the channel width at low temperatures.

Although momentum relaxation suppresses the geometry-dependent rectification, inertia can still produce a small nonlinear correction to the electrochemical potential. In the strongly momentum-relaxing limit, this takes the form of a Bernoulli term $-m^* v^2/2$, where $m^*$ is the effective mass and $v$ the local drift velocity~\cite{hui2021beyond}. As derived in Supplemental Material VI C, the corresponding voltage drop depends only on the local drift velocities at the voltage probes and vanishes for probes at equivalent positions with equal drift speeds. For $m^*\approx3m_e$~\cite{ramshaw2015quasiparticle}, the upper bound of this contribution is $m^*v_{\mathrm{tr}}^2/(2e)\approx20\,\mathrm{nV}$–$1\,\mu\mathrm{V}$, which is more than an order of magnitude below our resolution and below the thermoelectric voltage (see Table~\ref{tab:budget}). The actual contribution is expected to be even smaller because the voltage probes are connected to wide leads, where the current density is reduced.

\subsection{Implications for other nonreciprocal transport experiments} \label{disc_outlook}

The thermoelectric voltage of Eq.~(\ref{eq:thermo}) is not specific to TVs or to YBCO. It is expected in any conductor in which both the Joule heating and the Seebeck coefficient are not uniform, and it has the same current dependence and the same parity as for example a hydrodynamic second-order response. Already a Seebeck variation of $1~\mu$V\,K$^{-1}$ in combination with a temperature difference of 1~K results in a second-order voltage of $1~\mu$V. Here we want to point out some experiments of current interest for which this contribution has to be considered.

A first example is the search for electronic orders that break inversion symmetry. In YBCO, optical second-harmonic generation indicates that inversion symmetry is broken below the pseudogap temperature $T^*$~\cite{zhao2017global}. Such an order allows for a second-order electrical response. This is analogous to the nonlinear transport induced by the quantum metric in antiferromagnets that break both inversion and time-reversal symmetry.~\cite{gao2023quantum,wang2023quantum}. A nonreciprocal voltage which sets in at $T^*$ in YBCO nanowires~\cite{Arpaia2018,Wahlberg2021} would be an independent transport signature of this order. However, the Seebeck coefficient of cuprates and its doping dependence change strongly with temperature in the pseudogap regime~\cite{obertelli1992systematics}. A thermoelectric voltage due to doping inhomogeneity is expected to show a temperature dependence which could be mistaken for the onset of a non-thermal response.

A second example is given by experiments in a magnetic field. Here the Nernst effect converts the temperature gradients caused by Joule heating into a voltage that is quadratic in the current and odd in the field. For fields perpendicular to the current this is the current and field dependence of the electrical magnetochiral anisotropy~\cite{rikken2001electrical,tokura2018nonreciprocal}. Nernst voltages have indeed been identified as the origin of second-harmonic signals in NbAs nanobelts~\cite{zhang2021thermoelectric} and in spin-orbit torque bilayers~\cite{roschewsky2019spin}. In cuprates the Nernst signal is enhanced above $T_c$, in particular in the underdoped regime~\cite{wang2006nernst}.

A third example is the superconducting diode effect, which has recently been reported at zero magnetic field also for cuprates~\cite{qi2025high}. Geometrically asymmetric nanostructures such as TVs are natural candidates to study nonreciprocal critical currents. However, a polarity-dependent critical current can also result from asymmetric vortex entry barriers at the device edges in the presence of screening currents~\cite{hou2023ubiquitous}, and from thermoelectric effects in combination with a geometrical asymmetry~\cite{nagata2025field}.

\section{CONCLUSIONS} 
\label{conclusions}

We measured the polarity dependence of the current--voltage characteristics of YBCO Tesla valves and reference bridges in the normal state at $T\approx100$~K. After correcting for the drift of the bath temperature, the resolution of the voltage asymmetry is $\approx 10^{-4}$ of the applied voltage. In \mbox{10~nm}-thick TVs we observe a nonreciprocal voltage of up to 0.5~mV. It is comparable in magnitude and current dependence to the thermoelectric voltage obtained from electrothermal simulations which include a local variation of the Seebeck coefficient, and it is strongly reduced when the current injection points are widened. This is in line with the thermoelectric origin of nonreciprocal signals reported for NbAs nanobelts~\cite{zhang2021thermoelectric} and FeSe~\cite{nagata2025field}. Our experiment shows no evidence for a nonreciprocal response due to hydrodynamic electron flow. Moreover, we estimate that inertial effects generate voltages of the order of $1~\mu$V or below in our devices. The observation of hydrodynamic rectification would require a momentum-relaxing mean free path which exceeds the device width by about three orders of magnitude. Our observations point towards an optimization of the thermal design of the device, rather than a further reduction of its dimensions, for the detection of second-order transport of hydrodynamic origin. Measurements of the second-harmonic voltage as a function of frequency across the thermal cutoff of the film might possibly allow one to separate hydrodynamic from thermoelectric contributions.

\section*{\textbf{Supplemental Material}} 
See the Supplemental Material for details of the experimental setup, an extended description of the thermal-resistance subtraction, and a schematic of the data processing. It also includes supporting data on the temperature dependence of the critical current density, $J_c(T)$, and a detailed description of the electrothermal COMSOL simulations of the Tesla valve
devices. Finally, it presents a hydrodynamic model of electron flow in the Tesla valve, including numerical simulations of the diodicity as a function of the Reynolds number and the momentum-relaxation rate, and the derivation of the estimate for the inertial contribution to the voltage asymmetry.

\section*{\textbf{Data availability }} 
The data that support the findings of this study are available from the corresponding author upon reasonable request. 
 
\begin{acknowledgments}
We acknowledge support by the Swedish Research Council (VR) under Grants No.~2022-04334 (F.L.), No.~2020-05184 (T.B.), and No.~2024-04485 (J.H.), and by the Knut and Alice Wallenberg Foundation under Scholar Grant No.~2023-0341 (F.L.) and Project Grant No.~2024-0129 (F.L., U.G., J.H.). The work of J.H. was also supported by the Olle Engkvist Foundation (Grant No.~233-0339), the Carl Trygger Foundation (Grant No.~CTS26:4860), and Nordita. We further acknowledge support from the Swedish infrastructure for micro- and nanofabrication, MyFab, and from the Area of Advance Nano at Chalmers University of Technology.
\end{acknowledgments}

\section*{\textbf{Author contributions}} 
N.A.H., T.B., and F.L. conceived the experiments. J.H. and U.G. contributed theoretical insights and discussions that helped shape the conceptual framework of the study. N.A.H. grew the films with
support from A.K and K.R.. N.A.H fabricated the devices, performed the measurements, and analyzed the experimental data. The measurement setup was developed with support from K.R. and T.B.. N.A.H. and T.B. interpreted the experimental results. J.H., U.G., and V.F. contributed to the theoretical interpretation of the results. N.A.H. and T.B. wrote the manuscript, with sections written by V.F. and J.H. and contributions from all authors.

\nocite{golubev2014effect, bardeen1962critical, hui2021beyond, landau1959lifshitz}

\bibliography{Maintext_NAH_v3}

\end{document}